\documentclass[aps,physrev,superscriptaddress,twocolumn]{revtex4-2}

\usepackage{graphicx}
\usepackage{amsmath,amssymb}
\usepackage{booktabs,multirow}
\usepackage{xcolor,mathrsfs,textcomp,url}
\usepackage{hyperref}

\begin{document}

\title{Transfer-learning-enhanced denoising for open-field interference suppression with Rydberg sensors}

\author{Zongkai Liu}
\thanks{These authors contributed equally to this work.}
\email[Contact author: ]{lzk1997@sxu.edu.cn}\affiliation{State Key Laboratory of Quantum Optics Technologies and Devices, Shanxi University, Wucheng Road, Taiyuan, 030006, Shanxi, China}
\affiliation{Collaborative Innovation Center of Extreme Optics, Shanxi University, Wucheng Road, Taiyuan, 030006, Shanxi, China}

\author{Huizhen Wang}
\thanks{These authors contributed equally to this work.}
\affiliation{State Key Laboratory of Quantum Optics Technologies and Devices, Shanxi University, Wucheng Road, Taiyuan, 030006, Shanxi, China}
\affiliation{Collaborative Innovation Center of Extreme Optics, Shanxi University, Wucheng Road, Taiyuan, 030006, Shanxi, China}

\author{Qiming Ren}
\affiliation{State Key Laboratory of Quantum Optics Technologies and Devices, Shanxi University, Wucheng Road, Taiyuan, 030006, Shanxi, China}
\affiliation{Collaborative Innovation Center of Extreme Optics, Shanxi University, Wucheng Road, Taiyuan, 030006, Shanxi, China}

\author{Yanjie Tong}
\affiliation{State Key Laboratory of Quantum Optics Technologies and Devices, Shanxi University, Wucheng Road, Taiyuan, 030006, Shanxi, China}
\affiliation{Collaborative Innovation Center of Extreme Optics, Shanxi University, Wucheng Road, Taiyuan, 030006, Shanxi, China}

\author{Yijie Zhang}
\affiliation{State Key Laboratory of Quantum Optics Technologies and Devices, Shanxi University, Wucheng Road, Taiyuan, 030006, Shanxi, China}
\affiliation{Collaborative Innovation Center of Extreme Optics, Shanxi University, Wucheng Road, Taiyuan, 030006, Shanxi, China}

\author{Ruohao Zhi}
\affiliation{State Key Laboratory of Quantum Optics Technologies and Devices, Shanxi University, Wucheng Road, Taiyuan, 030006, Shanxi, China}
\affiliation{Collaborative Innovation Center of Extreme Optics, Shanxi University, Wucheng Road, Taiyuan, 030006, Shanxi, China}

\author{Jiayi Yang}
\affiliation{State Key Laboratory of Quantum Optics Technologies and Devices, Shanxi University, Wucheng Road, Taiyuan, 030006, Shanxi, China}
\affiliation{Collaborative Innovation Center of Extreme Optics, Shanxi University, Wucheng Road, Taiyuan, 030006, Shanxi, China}

\author{Shuaiyang Zhang}
\affiliation{State Key Laboratory of Quantum Optics Technologies and Devices, Shanxi University, Wucheng Road, Taiyuan, 030006, Shanxi, China}
\affiliation{Collaborative Innovation Center of Extreme Optics, Shanxi University, Wucheng Road, Taiyuan, 030006, Shanxi, China}

\author{Yongxin Lv}
\affiliation{State Key Laboratory of Quantum Optics Technologies and Devices, Shanxi University, Wucheng Road, Taiyuan, 030006, Shanxi, China}
\affiliation{Collaborative Innovation Center of Extreme Optics, Shanxi University, Wucheng Road, Taiyuan, 030006, Shanxi, China}

\author{Geng Wang}
\affiliation{State Key Laboratory of Quantum Optics Technologies and Devices, Shanxi University, Wucheng Road, Taiyuan, 030006, Shanxi, China}

\author{Runze Liu}
\affiliation{State Key Laboratory of Quantum Optics Technologies and Devices, Shanxi University, Wucheng Road, Taiyuan, 030006, Shanxi, China}

\author{Xinyi Jiang}
\affiliation{State Key Laboratory of Quantum Optics Technologies and Devices, Shanxi University, Wucheng Road, Taiyuan, 030006, Shanxi, China}

\author{Wenguang Yang}
\affiliation{State Key Laboratory of Quantum Optics Technologies and Devices, Shanxi University, Wucheng Road, Taiyuan, 030006, Shanxi, China}
\affiliation{Collaborative Innovation Center of Extreme Optics, Shanxi University, Wucheng Road, Taiyuan, 030006, Shanxi, China}

\author{Junyao Xie}
\affiliation{State Key Laboratory of Quantum Optics Technologies and Devices, Shanxi University, Wucheng Road, Taiyuan, 030006, Shanxi, China}
\affiliation{Collaborative Innovation Center of Extreme Optics, Shanxi University, Wucheng Road, Taiyuan, 030006, Shanxi, China}

\author{Hao Zhang}
\affiliation{State Key Laboratory of Quantum Optics Technologies and Devices, Shanxi University, Wucheng Road, Taiyuan, 030006, Shanxi, China}
\affiliation{Collaborative Innovation Center of Extreme Optics, Shanxi University, Wucheng Road, Taiyuan, 030006, Shanxi, China}

\author{Liantuan Xiao}
\affiliation{State Key Laboratory of Quantum Optics Technologies and Devices, Shanxi University, Wucheng Road, Taiyuan, 030006, Shanxi, China}
\affiliation{Collaborative Innovation Center of Extreme Optics, Shanxi University, Wucheng Road, Taiyuan, 030006, Shanxi, China}

\author{Suotang Jia}
\affiliation{State Key Laboratory of Quantum Optics Technologies and Devices, Shanxi University, Wucheng Road, Taiyuan, 030006, Shanxi, China}
\affiliation{Collaborative Innovation Center of Extreme Optics, Shanxi University, Wucheng Road, Taiyuan, 030006, Shanxi, China}

\author{Linjie Zhang}
\email[Contact author: ]{zlj@sxu.edu.cn}
\affiliation{State Key Laboratory of Quantum Optics Technologies and Devices, Shanxi University, Wucheng Road, Taiyuan, 030006, Shanxi, China}
\affiliation{Collaborative Innovation Center of Extreme Optics, Shanxi University, Wucheng Road, Taiyuan, 030006, Shanxi, China}

\date{\today}

\begin{abstract}
Rydberg-atom microwave sensors offer atomic-scale sensitivity for next-generation broadband radar reception, yet real-world open-field interference degrades spectral quality and measurement reliability, hindering practical deployment. Here we present a transfer-learning-enhanced self-supervised denoising framework for open-field interference suppression. By adopting source-domain pre-training and fine-tuning with hierarchical freezing, the proposed approach suppresses noise, multipath clutter, and broadband jamming with limited training data. In the dual-tone scenario trained on small datasets, our method surpasses wavelet filtering, Kalman filtering, and 10,000-shot averaging. Meanwhile, under large dataset conditions (e.g., exceeding 1,000 samples)it reduces training time by approximately$\sim 30$ \% with SNR differences below $0.2 \ \mathrm{dB}$ compared with full end-to-end retraining. For FMCW radar denoising, the performance of transfer learning improves monotonically with the number of training samples, and the 800-sample model outperforms the 10,000-shot benchmark, verifying the transferability of learned frequency-domain features to practical CW radar denoising.  The model suppresses spurious peaks for pure-noise inputs and maintains low false-alarm rates at a $5\ \mathrm{dB}$ radar detection threshold. For multipath-distorted signals, the mean SNR improves from $7.84\pm1.77\ \mathrm{dB}$ to $11.30\pm0.56\ \mathrm{dB}$ with narrowed SNR statistical dispersion. Under broadband jamming at $7.38 \ \mathrm{dB}$ input SNR, the method lifts mean SNR to $8.66\ \mathrm{dB}$ and cuts SNR standard deviation from $1.44$ to $0.44 \ \mathrm{dB}$. This approach supports future open-field Rydberg-atom radar operation.
\end{abstract}


\maketitle

\section{Introduction}\label{sec1}
\twocolumngrid
Driven by advances in quantum radio‑frequency metrology, Rydberg‑atom microwave sensors leveraging electromagnetically induced transparency (EIT) and Autler‑Townes (AT) splitting represent a compelling next‑generation platform for broadband microwave reception \cite{Sedlacek2012Microwave,Broadband2014Hollyway,Eric2019atomic,jing2020atomic,JPShaffer2021IEEE,ZHANGhao2024Rydberg,Hollyay2024Rydberg,Somaweera2025photonics,Hu26Reactive,Wei2026Application} and radar detection, offering exceptional field sensitivity at the atomic scale \cite{Meyer2020Assessment,Fancher2021Rydberg, ding2022enhanced, HaiTaoTu2024Approching, Yan2025cplSagnacEnhanced,ZhangYaoWen2026Resolutions}. The state‑of‑the‑art Rydberg sensing systems are largely validated in well controlled laboratory environments. However, in real‑world open‑field settings, sensors face complex heterogeneous interference, including Gaussian noise, laser‑induced \(1/f\) noise, impulse disturbances, multipath clutter and broadband jamming \cite{jing2020atomic,CONFORTI2020noises,ZHANGhao2024Rydberg,Yu2025Noise,Yan2025Subshotnoise}. These corruptions distort the EIT and AT spectral features, induce baseline drift and peak deformation, degrade the signal‑to‑noise ratio (SNR) and erode the measurement reliability. Effective denoising is therefore a critical prerequisite for practical field deployment of Rydberg‑atom radar systems.

Classical denoising techniques such as wavelet filtering \cite{806084,FANG2004wavelet,GrossmannMorlet+2006+126+139,HUIMIN20121354,8404418}  and Kalman filtering \cite{Kheirati2022Kalman,Grewal2025,xiang2025Kalman} demand manual hyper‑parameter tuning and prior knowledge of noise statistics, showing limited cross‑scenario generalisation and poor balance between noise suppression and spectral‑feature preservation. Multi‑shot averaging improves SNR but incurs long acquisition latency and compromises real‑time performance, restricting real‑world applicability \cite{Boudreaux1986Time,dantus2004experimental}. Deep learning based signal processing provides promising alternatives \cite{LSTM1997,grossberg2013recurrent,Greff2017LSTM,yu2019deep,van2020review,vaswani2017attention,Liu2021Transformer,Veenu2023self,Wang2024Self}, yet existing solutions suffer notable bottlenecks for Rydberg measurements. Supervised denoising requires expensive clean‑noisy paired datasets that are difficult to obtain due to strict atomic‑state calibration requirements. Generic deep models require full retraining under new interference conditions \cite{Vincent2008Extracting,Sterzentsenko2019Self}, imposing a high computational overhead.  Previous deep‑learning studies on Rydberg signals focus mainly on ideal‑laboratory spectral fitting or simple denoising \cite{Liu2022Deeplearning}; comprehensive benchmarks covering multipath clutter, broadband jamming, false‑alarm performance, and computational overhead under open‑field conditions remain largely unexplored.

Here, we develop a transfer‑learning‑enhanced self‑supervised denoising framework tailored for Rydberg‑atom microwave spectra. Based on Transformer encoders, our scheme performs source‑domain pre‑training on open‑field spectral datasets and adopts a hierarchical‑freezing strategy for target‑domain fine‑tuning. The model is validated in multiple realistic interference scenarios, including dual‑tone signals, frequency‑modulated continuous‑wave radar echoes, pure‑noise backgrounds, multipath‑distorted waveforms, and broadband‑jamming data. We experimentally reveal a critical sample size threshold that governs the valid denoising performance for each interference condition. Sufficient fine tuning of the data enables the network to learn physically consistent spectral features and yields a stable reconstruction. We benchmark our approach against conventional filtering algorithms and full end‑to‑end retraining, evaluating denoising gain, false‑alarm behavior, and computational overhead. The presented framework achieves strong generalization cross scenarios  and reduces data and computation requirements for Rydberg sensing. Consistent performance across various interference scenarios demonstrates strong generalization, providing a signal‑processing solution towards open‑field Rydberg‑atom radar operation.

\section{Experimental setup}\label{sec2}

\begin{figure*}
    \centering
    \includegraphics[width=\linewidth]{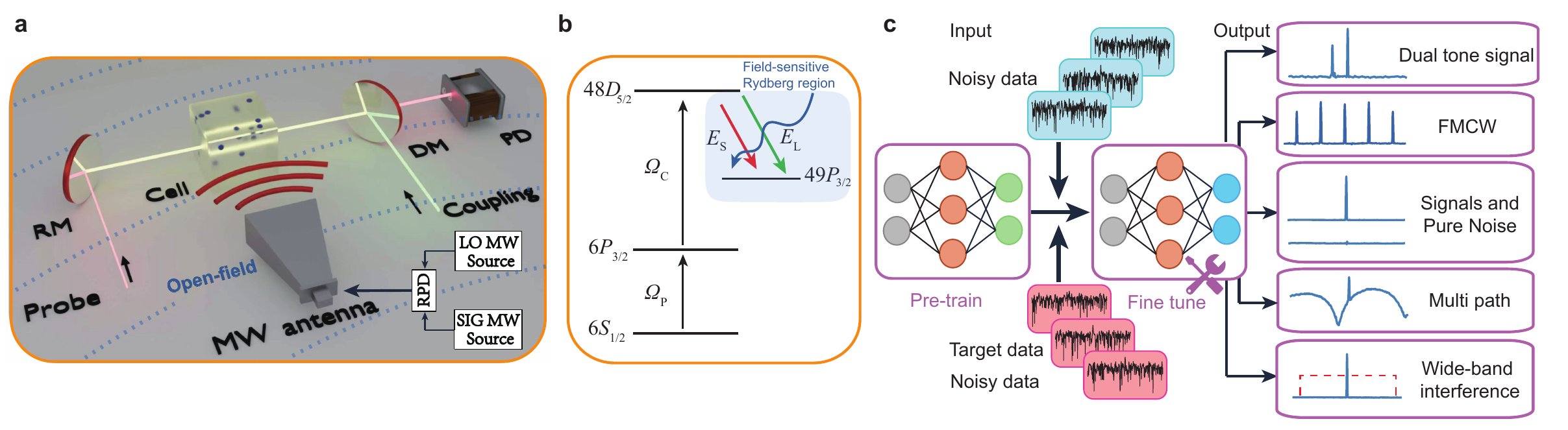}
        \caption{Overall schematic diagram of the Rydberg-atom-based microwave sensing and transfer-learning denoising framework. (a) Open-field experimental setup for room-temperature caesium Rydberg atom  microwave sensing (blue dashed curves means open field), including reflection mirror, caesium vapour cell, signal microwave source, ocal-oscillator microwave source, radio-frequency power divider, microwave antenna, dichroic mirror and photodetector. (b) Energy-level diagram of caesium Rydberg-state transitions. $\Omega_{P}$, $\Omega_{C}$ denote Rabi frequencies of probe and coupling lasers; $E_{S}$, $E_{L}$ are electric-field amplitudes of signal and local-oscillator (LO) microwave driving the $48D_{5/2}\leftrightarrow49P_{3/2}$ Rydberg transition. Blue square area is field-sensitive Rydberg region, with red, green and blue arrows for signal, local microwave and ambient electromagnetic perturbation. (c) Pipeline of the transfer-learning denoising model: source-domain pre-training yields the baseline model; noisy target-domain spectra are fed for fine-tuning. During fine tuning,  the first several layers are frozen and the last few layers are trained (different colour of the last layer in the pre-train and fine-tune model). }
\label{fig:experimental}
\end{figure*}

Figure \ref{fig:experimental} illustrates the overall scheme of the proposed Rydberg‑atom microwave detection combined with transfer learning based denoising, which consists of the Rydberg atomic detection experimental system and the transfer‑learning denoising network.

The optical and microwave hardware layout is shown in Fig.\ref{fig:experimental}(a). A ladder‑type two‑photon excitation scheme is implemented for  25 $^\circ C$ caesium atoms at room temperature  inside a vapour cell. The 852\,nm probe laser resonantly drives the atomic transition $6S_{1/2}(F=4)\rightarrow 6P_{3/2}(F=5)$, and a 509.54\,nm coupling laser further excites atoms to the target Rydberg state $48D_{5/2}$. Both lasers are frequency stabilised: the probe laser is locked via saturated‑absorption spectroscopy, while the coupling laser is referenced to the EIT resonance of the $48D_{5/2}$ Rydberg state. Intrinsic noise characteristics of the Rydberg atomic sensor are characterised in Appendix, Noise spectrum of the Rydberg system. Linearly polarised probe and coupling beams counter‑propagate and spatially overlap within the vapour cell to establish the electromagnetically induced transparency (EIT) configuration \cite{ZHANGhao2024Rydberg,Hollyay2024Rydberg}. The transmitted probe‑beam intensity is recorded by a high‑sensitivity photodetector to obtain EIT spectral responses. The corresponding caesium atomic energy‑level configuration for this two‑photon excitation and microwave‑driven Rydberg‑state transition is illustrated in Fig.\ref{fig:experimental}(b), where $\Omega_{P}$ and $\Omega_{C}$ denote the Rabi frequencies of the probe and coupling lasers.

The Rydberg‑atom superheterodyne configuration enables the detection of single‑tone, dual-tone, and multi‑tone microwave signals (see Appendix, Lindblad master‑equation of superheterodyne detection). Phase‑synchronized microwave fields, including a high‑power local oscillator (LO) and weak multi‑frequency target signals, are combined and radiated toward the caesium vapour cell by a standard‑gain horn antenna. That weak signal includes multiple scenarios  such as  dual‑tone beat signals, frequency modulated continuous wave (FMCW) signals, signal‑only and pure‑noise cases, multipath interference, and wide‑band interference. The Rydberg atomic ensemble acts as an in-situ non-linear mixer: the LO frequency is tuned to the $48D_{5/2}\rightarrow49P_{3/2}$ Rydberg transition, whereas target microwave signals are frequency‑offset from this transition. In Fig. \ref{fig:experimental}  $E_{S}$, $E_{L}$ represent the electric‑field amplitudes of the signal and local‑oscillator microwave fields. Atomic heterodyne beating generates intermediate‑frequency (IF) components on the order of tens of kilohertz, which are encoded onto the transmitted probe light and then acquired by the photodetector. The calibration of the system relies on the Autler–Townes splitting induced by microwave fields to build the quantitative relation between the input microwave power and the amplitude of the electric‑field inside the vapour cell.

The two‑stage workflow of our transfer‑learning‑enhanced denoising pipeline is illustrated in Fig. \ref{fig:experimental}. The network first undergoes full source‑domain pre‑training to build a baseline model capturing general signal‑and‑noise statistics (see Appendix, Source‑domain pre-training). For domain adaptation, pre‑trained weights are fine‑tuned using limited open‑field Rydberg‑sensing target‑domain spectra  (see Appendix, Target‑domain fine‑tuning). Once fine‑tuned, the model accepts diverse noisy sensing inputs and outputs cleaned spectra across practical operating scenarios: dual‑tone beats, FMCW echoes, signal‑only and pure‑noise backgrounds, multipath distortion and broadband interference (for theoretical analysis, see Appendix, Theoretical Analysis of Noise Reduction) .

\section{Results}\label{sec3}
\subsection{Dual-tone signal}

\begin{figure*}
    \centering
    \includegraphics[width=\linewidth]{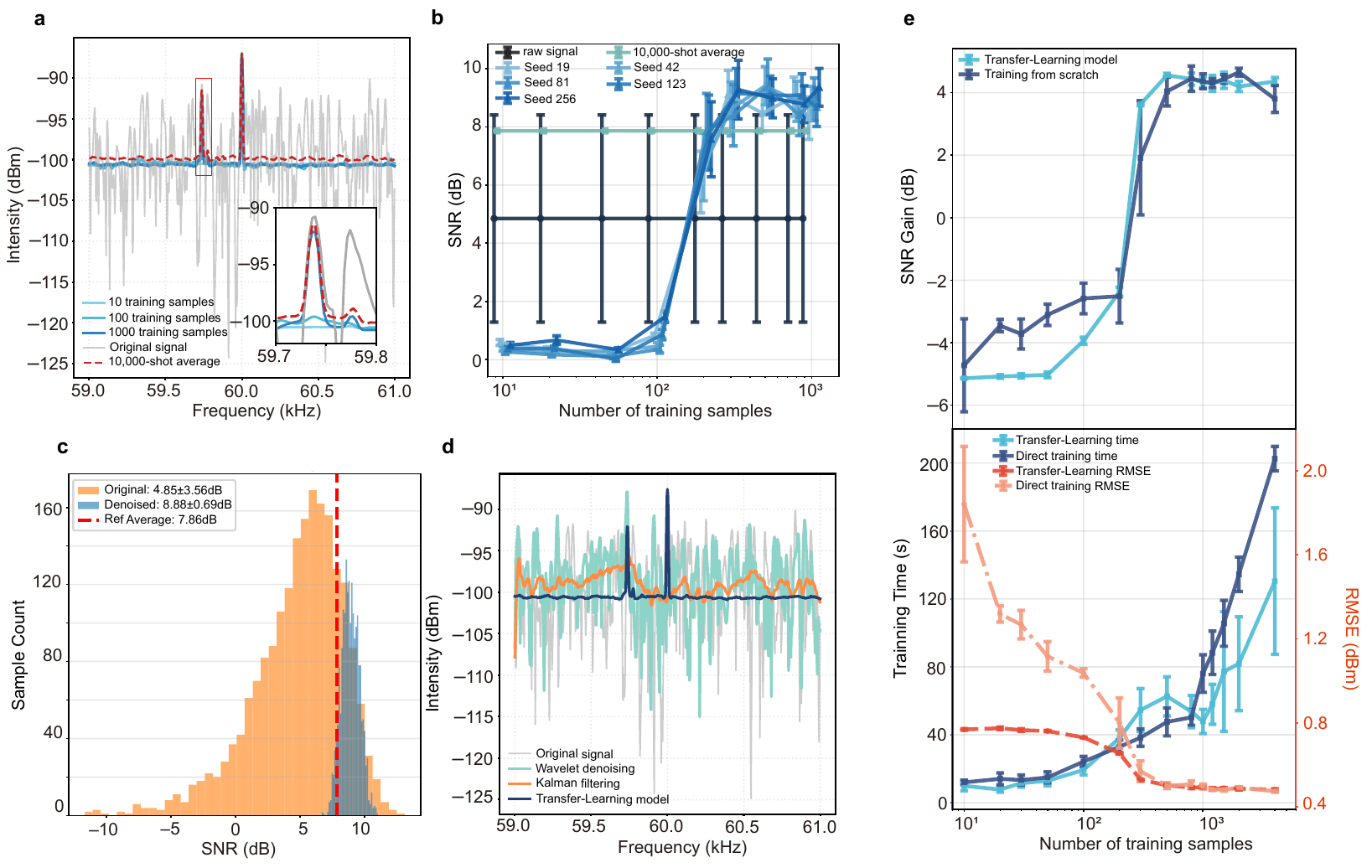}
    \caption{Transfer learning denoising for dual-tone signals with variable target-domain training sample sizes. (a) Denoised frequency spectra: grey, raw noisy signal; light/medium/dark blue, transfer learning with 10, 100, 1000 training samples; red dashed line, 10,000-shot averaging reference. Inset magnifies the dual-tone peak. (b) Denoising SNR versus training sample size (logarithmic horizontal axis) for multiple random seeds. Green bars: 10,000-shot averaged SNR; black line: raw signal SNR; blue error-bar curves: outputs from models with different seeds(error bars: tandard deviation).  (c) SNR distribution histogram (800 training samples): raw ($4.85\pm3.56\ \mathrm{dB}$, mean $\pm$ standard deviation) versus denoised ($8.88\pm0.69\ \mathrm{dB}$). (d) Spectral benchmark across denoising strategies: raw signal(gray), Kalman filtering(orange), wavelet denoising(green) and transfer learning(blue). (e) Upper: SNR gain relative to 10,000-shot averaging for transfer learning and direct training. Both saturate above $\sim 300$ samples; direct training achieves marginally higher saturated SNR gain, while transfer learning reaches comparable performance with fewer training samples. Lower: Training wall time (solid curves, primary vertical axis) and test Root-Mean-Square Error (RMSE (dBm), dashed lines, secondary vertical axis) for transfer learning (light blue solid curve and red dashed curve) and learning from scratch (dark blue curve and orange dashed curves). Error bars represent the standard deviation across five independent random seeds.}

    \label{fig:dual}
\end{figure*}

To verify the generalization of learned transferable feature representations for practical radar measurement scenarios, we first carry out the denoising task on dual‑tone signals. We generate two different amplitude tones signal at frequencies  \(8.70\ \mathrm{GHz}+60 \ \mathrm{kHz}\) and \(8.70\ \mathrm{GHz}+59.73 \ \mathrm{kHz}\), with input SNR $9.88\pm1.87$ dB and $4.85\pm3.56\ \mathrm{dB}$, respectively, when the LO is a monotone microwave with frequency  \(8.70\ \mathrm{GHz}\).  Taking advantage of the quantum‑mixing property of Rydberg atoms, beat‑note amplitude envelope at 59$\sim$61 kHz is produced, as shown in Fig. \ref{fig:dual}(a) gray curve. The challenge lies in separating the two closely spaced peaks from strong background noise without distorting their relative amplitudes and frequency. For dual‑tone signals, the baseline model is optimized only for single dominant peaks and lacks fitting capability for weak secondary peaks that are unseen during training.

As shown in Fig. \ref{fig:dual}(a) inset,  when increasing the transfer target-domain training samples from 10 to 1000, the transfer learning method achieves noise reduction even with a limited training set size (gradient blue).  Its frequency-domain noise suppression approximates the conventional 10,000-shot averaging method while preserving the weak secondary peak and introducing negligible distortion to target signals. 

Comprehensive quantitative and frequency-domain denoising results on the target-domain test set (with 800 independent samples) are summarized in Fig. \ref{fig:dual}.  To validate the generalisation  of the transfer learning strategy for weak signal features under untrained operating conditions, the weak secondary tone acts as the core evaluation object for the calculation of  signal-to-noise ratio (SNR)  and the root‑Mean‑Square Error (RMSE) between the averaging of 10,000 samples (see Appendix, \textit{SNR and RMSE performance metrics}). Specifically, the signal power corresponding to the secondary peak is extracted. And the noise power is estimated as the mean power over the remaining frequency bins across the measured spectral range (59.0 kHz-59.736 kHz and 59.738-61 kHz), and the detailed calculation procedure is provided in Appendix.

Figure \ref{fig:dual}(b) plots denoising SNR versus target-domain training set size on a logarithmic axis. Two SNR baselines are provided for reference: the black curve correspond to 10,000-samples raw single‑sample SNR without spectral averaging, which retains a high noise floor; the green line denotes the SNR computed from the spectral‑averaged 10,000-samples reference spectrum. The results reveal a critical sample‑size threshold for transfer learning (about 200 target-domain samples): effective denoising cannot be realized below this threshold, whereas adequate training set size pushes the denoised SNR across the 10,000-samples averaging baselines (black and green curves in Fig. \ref{fig:dual} (b))and mitigates signal distortion (blue cureves in Fig. \ref{fig:dual} (a)). The convergence stability against random initialization is also examined in Fig. \ref{fig:dual}(b) (gradient blue curves). All models converge synchronously once the training set size exceeds 200, and SNR from different seeded models converges to a unified saturated region for training set size  $\geq$ 500, verifying strong robustness free from random initialization failure. 

The SNR distribution histogram is shown in Fig. \ref{fig:dual}(c).  Both the raw‑signal and the denoised-signal histograms adopt an identical test set, to guarantee a fair comparison. The orange histogram corresponds to raw noisy spectra, while the light‑blue histogram corresponds to outputs of the transfer‑learning model; the red dashed line marks the SNR of the 10,000-sample averaged reference spectrum (same as the green horizontal line in Fig. \ref{fig:dual} (b)). This histogram demonstrates that transfer training increases total SNR in the test set from 4.85 to 8.88 and reduces statistical dispersion from 3.56 to 0.69 dB in standard deviation, which confirms stabilised denoising outputs.

To further highlight the advantages of the data-driven transfer learning paradigm, we carry out a comparison with two classical model-based denoising algorithms, i.e. wavelet threshold denoising and Kalman filtering. The frequency-domain spectral outputs are shown in Fig. \ref{fig:dual}(d). For baseline implementations, wavelet threshold denoising adopts the Daubechie-4 wavelet basis with soft-thresholding strategy and six‑level signal decomposition. The Kalman filter is manually tuned with optimised process‑noise and measurement‑noise covariance matrices to achieve optimal overall denoising performance on the given dataset. Conventional model‑based methods either leave residual noise floor or distort the faint dual‑tone peaks: wavelet denoising tends to over‑attenuate the weak secondary peak, while Kalman filtering cannot sufficiently eliminate background noise. In contrast, the transfer learning model flattens the spectrum floor across the entire frequency band, thoroughly eliminates random fluctuations and periodic interference, and fully preserves dual-tone characteristic peaks without amplitude decay or waveform distortion.  Using learned signal priors, transfer learning achieves uniform full-band denoising and delivers comprehensive frequency-domain performance.

With the baseline performance of transfer learning established, we further benchmark the proposed scheme against end-to-end direct training under equivalent denoising constraints, as illustrated in Fig. \ref{fig:dual}(e). Training and inference of both models are performed on a workstation equipped with an Intel Core i7-12700 CPU (2.10 GHz)and 32 GB of RAM.

Figure \ref{fig:dual}(e) upper panel presents the SNR gain against 10,000-averaging curves for the two training strategies (light blue: transfer learning, dark blue: training from scratch). Both methods yield a negative SNR gain and fail to suppress noise with a small training set size. When the sample size exceeds 300, the SNR gain increases rapidly and gradually reaches saturation.
Under identical training data size and early stopping patience, indicating nearly equivalent denoising capability. However, transfer learning reaches a comparable denoising performance with more than 200 fewer total samples. Figure \ref{fig:dual}(e) lower panel compares training wall-clock time and test-set RMSE.  As the sample size increases further \(>500\), direct training exhibits a much steeper upward slope and a substantially higher computational cost. Specifically, when the sample size exceeds 1,000, the training time of transfer learning is significantly lower than that of direct training, achieving a reduction of approximately $\sim 30$ \%. In contrast, transfer learning maintains a more stable and moderate growth in training time. Furthermore, transfer learning maintains a lower RMSE in the small-sample regime, and the two approaches converge to similar RMSE levels (approximately 0.47) with abundant training set size (approximately 4000). Here, RMSE is computed between the spectra and the ground‑truth reference which is obtained by the time average of all testing set. A decreasing RMSE with increasing target-domain training samples and training wall-clock time indicates that the model learns intrinsic dual‑tone spectral features rather than trivial spectral smoothing, ruling out spurious SNR improvement caused by over-smoothing. As a result, for matched operating points that deliver the same SNR gain and RMSE, transfer learning consumes fewer training samples and a shorter training duration, which reduces both the cost of data acquisition and the computational burden.

\subsection{Frequency modulated continuous wave}

\begin{figure*}
    \centering
    \includegraphics[width=\linewidth]{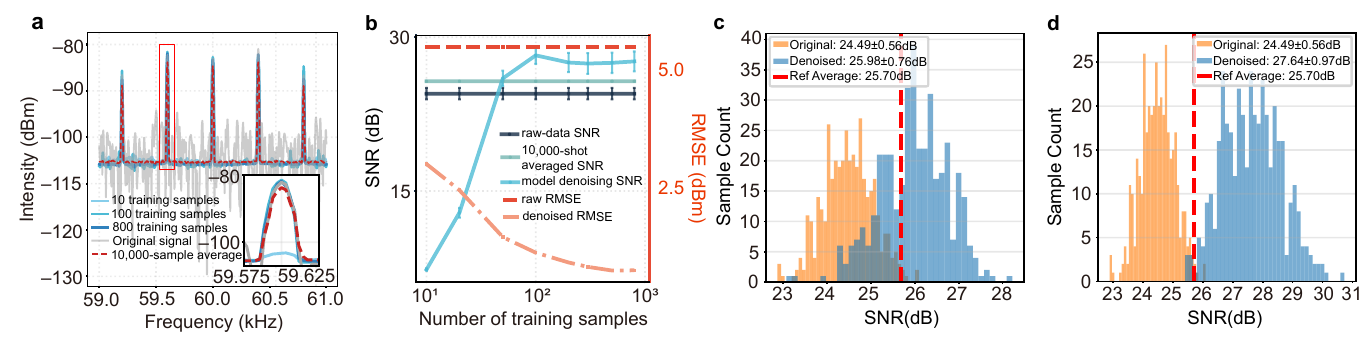}
    \caption{Transfer learning denoising for FMCW radar signals. (a) Spectra of denoised FMCW signals: grey, raw noisy signal; light, medium and dark blue curves denote transfer learning outputs using 10, 100 and 800 training samples, respectively; red dashed line represents the 10,000-shot averaging reference. The inset magnifies a target peak region. Denoising performance improves monotonically with more training samples, and basic noise suppression is achieved with only 10 samples. (b) Denoising SNR and RMSE versus training sample size on a logarithmic axis. Black, green and light blue curves correspond to raw-data SNR, 10,000-shot averaged SNR and model denoising SNR, respectively (primary vertical axis, SNR (dB)); red and orange dashed curves represent raw RMSE and denoised RMSE, respectively (secondary vertical axis, RMSE (dBm)). A critical threshold around 50 samples is observed: the model underperforms raw signals below this threshold, while sufficient training data yields higher SNR and lower RMSE than multi-shot averaging. (c) SNR distribution histogram before and after denoising with 50 training samples. (d) SNR distribution histogram before and after denoising with 800 training samples. }
    \label{fig:FMCW}
\end{figure*}

To further evaluate the transfer‑learning capability on real‑world radar data, we perform sample size ablation experiments using denoising tasks for frequency-modulated continuous-wave (FMCW) radar signals, as shown in Fig. \ref{fig:FMCW}. The time-domain expression of the linear FMCW signal within a single sweep period is given by
\(s(t)=A_{0}\exp\!\left\{j2{\pi}t\left[f_{1}t+\frac{B}{2T_{c}}t\right]\right\},
\)
where \(A_{0}\) denotes the signal amplitude, \(T_{c}\) is the single sweep duration, \(f_{1}\) and \(f_{2}\) are the start and stop frequencies of the sweep, respectively, and \(B=f_{2}-f_{1}\) is the sweep bandwidth. The system adopts a superheterodyne measurement architecture. Within a single sweep period \(T_{c}=2.5\) ms, the microwave signal is linearly swept from the start frequency \(f_{1}=6.4970592\) GHz to the stop frequency \(f_{2}=6.4970608\) GHz, while the local oscillator (LO) microwave is fixed at \(f_{\mathrm{LO}}=6.497060\) GHz. Spectral analysis of the down-converted IF signal (beat by the LO and the linear FMCW signal) reveals five discrete frequency peaks at \(59.2\) kHz, \(59.6\) kHz, \(60.0\) kHz, \(60.4\) kHz and \(60.8\) kHz. These five peaks are centered at \(60.0\) kHz with an equal spacing of 400 Hz between adjacent peaks. This multi-tone FMCW signal serves as the target probing signal for the Rydberg atomic sensing system, embedded in background noise with -105 dBm floor. The baseline model is fine-tuned on 10$\sim$800 FMCW training samples. 

Aiming at the physical characteristic that signal energy in the FMCW spectrum concentrates on five fixed frequency peaks, the SNR are evaluated by the ratio of total accumulated peak power to average noise power, which matches the actual energy distribution of multi-peak FMCW signals. Specifically, the power values of the five signal peaks are converted from dBm to linear power (in mW) and summed to obtain the total signal power \(P_{\text{sig,total}}\). Meanwhile, the  five signal peaks are excluded from the spectrum, and all remaining frequency bins are taken as noise samples to calculate the average linear noise power \(P_{\text{noise,avg}}\). The SNR (in dB) of a single sample is further converted. 

Figure \ref{fig:FMCW}(a) presents spectral comparisons of denoised FMCW signals. Consistent with observations on dual-tone signals, the denoising performance of transfer learning improves monotonically with increasing training samples. As shown in Fig. \ref{fig:FMCW} (a) inset,  noise suppression is  not achievable with merely 10 training samples (light blue curve), and the signal waveform is not learned either. In contrast, after 100 and 800-sample training (dark blue curves), denoising reconstruction  produces spectra that closely match the 10,000-shot averaging reference, and the signal waveform is also recovered. Quantitative metrics in Fig. \ref{fig:FMCW}(b) again confirm the existence of a critical training set size threshold (approximately 50 samples).  Once the sample count exceeds the threshold, the SNR increases rapidly while the RMSE decreases correspondingly, ruling out spurious SNR improvement caused by over-smoothing. Finally, the model outperforms the 10,000-shot averaging benchmark with 800 training samples. The statistical histograms in Fig. \ref{fig:FMCW}(c) and Fig. \ref{fig:FMCW}(d) further support this conclusion. With only 50 training samples (Fig. \ref{fig:FMCW}(c)), the mean SNR of denoised results (blue bins) shifts rightward of the raw signal level (orange bins) but falls below 10,000-samples averaging reference (red dashed line). By contrast, training with 800 samples (Fig. \ref{fig:FMCW}(d)) shifts the SNR distribution toward higher values; all denoised samples (blue bins) exceed the raw signal level (orange bins), and most surpass the multi-shot averaging reference (red dashed line in Fig. \ref{fig:FMCW}(d)). 

The results obtained on FMCW radar signals are highly consistent with the conclusions drawn from dual-tone signal experiments. This consistency strongly proves that the learned frequency-domain feature extraction rules are not limited to simple dual-tone waveforms and can be migrated to practical continuous-wave radar signal denoising tasks.

\subsection{General Scenario of Mixed Signals and Pure Noise}

\begin{figure*}
    \centering
    \includegraphics[width=\linewidth]{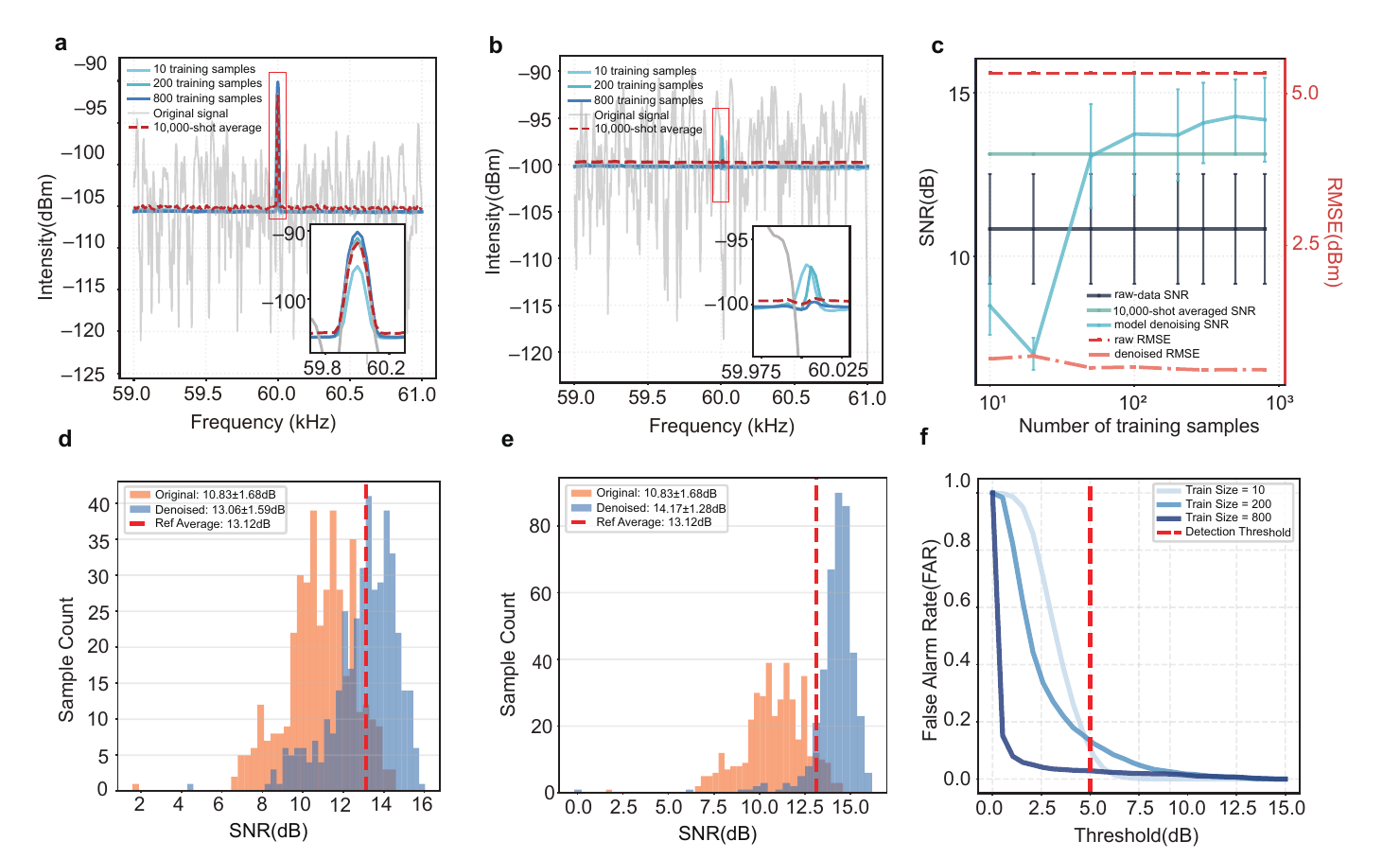}\caption{
Transfer learning denoising using mixed noisy-signal and pure-noise training samples. (a) Spectra of noisy signals containing valid targets: grey, raw noisy spectrum; light, medium and dark blue curves, transfer learning with 10, 200 and 800 training samples; red dashed line, 10,000-shot averaging reference. The inset magnifies the target peak and noise floor region. (b) Spectra of pure noise signals without targets: grey, raw noise; blue gradients, transfer learning outputs for 10, 200 and 800 samples; red dashed line, 10,000-shot averaging. The inset shows the noise floor region. (c) Denoising SNR and RMSE versus training sample size on a logarithmic axis. Black, blue and light blue curves denote raw-data SNR, 10,000-shot averaged SNR and model denoising SNR, respectively  (primary vertical axis, SNR (dB)); red and orange dashed curves represent raw RMSE and denoised RMSE, respectively (secondary vertical axis, RMSE (dBm)). (d, e) SNR distribution histograms before and after denoising with 50 and 800 training samples fine-tuning, respectively. Orange distributions correspond to raw noisy spectra, blue distributions correspond to model denoised outputs, and red dashed lines denote the SNR of the 10,000-shot averaged reference spectrum.  (f) False alarm rate (FAR) versus detection threshold for models trained on 10, 200 and 800 samples. The x-axis denotes detection threshold (dB), and the y-axis denotes FAR.  The red dashed line marks the practical radar detection threshold of 5 dB. }
\label{fig:addnoise}
\end{figure*}

To improve the baseline model's ability to discriminate genuine microwave‑signal components from pure‑noise backgrounds and thereby lower false‑alarm rates triggered by noise‑only inputs, we construct a dedicated transfer‑learning scenario trained on mixed samples. The target‑domain dataset for this scenario contains 2000 noisy microwave signal samples and 2000 pure‑noise samples. This 4000‑sample collection is split into training and test subsets following the same partitioning proportion adopted for the other target‑domain scenarios. Pure‑noise samples are acquired by switching off both the signal and LO microwave generators.

Consistent with the training strategy of previous scenarios, Each target‑domain training subset contains equal amounts of noisy signals and pure‑noise data. During fine‑tuning, the noisy‑noisy pair and pure‑noise–pure‑noise pair are fed into the transfer‑learning model as input‑output pairs. Input‑target pairs are strictly confined within individual files; no cross‑file pairing is performed. By jointly learning the data distribution of noisy signals and pure noise, the model can effectively distinguish universal features of microwave signals from pure noise, providing a fundamental feature extraction capability for subsequent complex distorted scenarios.

Figure \ref{fig:addnoise} further investigates denoising performance on target-domain noisy signals (Fig. \ref{fig:addnoise}(a)) and pure noise backgrounds (Fig. \ref{fig:addnoise}(b)). For noisy signal scenarios, the proposed method steadily suppresses background noise and retains complete target peaks. In pure‑noise scenarios, the model smooths the noise floor and suppresses spurious spectral peaks as the training‑set size increases, thereby eliminating additional sources of false alarms. 
Figure \ref{fig:addnoise}(c) corresponds to the model fine‑tuned on the mixed dataset and tested on noisy signals. When the size of training samples exceeds the threshold (approximately 50), the SNR increases rapidly while the RMSE decreases. Consequently, the model outperforms the 10,000‑sample averaging benchmark using 800 training samples. 
In Fig. \ref{fig:addnoise} (d), the 50-sample model produces spectra highly consistent with multi-frame averaging. Training with 50 samples shifts and narrows the SNR distribution exceeding the raw signal level. The standard deviation of SNR reduces from 1.68 dB to 1.59 dB.

Fig. \ref{fig:addnoise}(e) further shows the SNR distribution when fine‑tuned with 800 target‑domain samples. Benefiting from sufficient target‑domain data, the whole SNR distribution shifts further toward higher values and becomes more concentrated. The mean SNR increases from 10.83 dB for raw noisy spectra to 14.17 dB after denoising, a nd surpasses the reference value obtained from 10,000-sample averaging, accompanied by standard deviation reduction from 1.68 dB down to 1.28 dB. Compared with the 50‑sample case in Fig. \ref{fig:addnoise}(d), larger fine‑tuning data size yields higher average SNR and weaker statistical fluctuation, demonstrating that abundant target‑domain samples promote both denoising performance and output stability.

Figure \ref{fig:addnoise}(f) analyzes the false alarm rate (FAR), i.e., the probability that clutter is misidentified as targets, under variable detection thresholds for models trained with different sample sizes. For FAR evaluation, all test inputs are pure‑noise frames without real signal components. For each denoised pure‑noise spectrum, peak excess is defined as the difference between the spectral maximum and the per‑frame mean noise floor. A false alarm is triggered if this peak‑excess value exceeds the given detection threshold. The FAR is computed as the ratio between the number of false‑alarm frames and the total number of pure‑noise test frames. The FAR curves decrease monotonically as the threshold increases. Under the commonly used low-threshold setting in engineering practice of 5 dB \cite{skolnik1980introduction}, small-sample models (10 samples, light blue curve) suffer severe false alarms due to insufficient noise feature learning. The 800-sample model (dark blue curve) maintains the lowest FAR over the full threshold range. It suppresses clutter-induced false detections, thus preserving weak target responses and guaranteeing robustness for practical radar deployment.
\subsection{Multi-path effect noise}

\begin{figure*}
    \centering
    \includegraphics[width=1\linewidth]{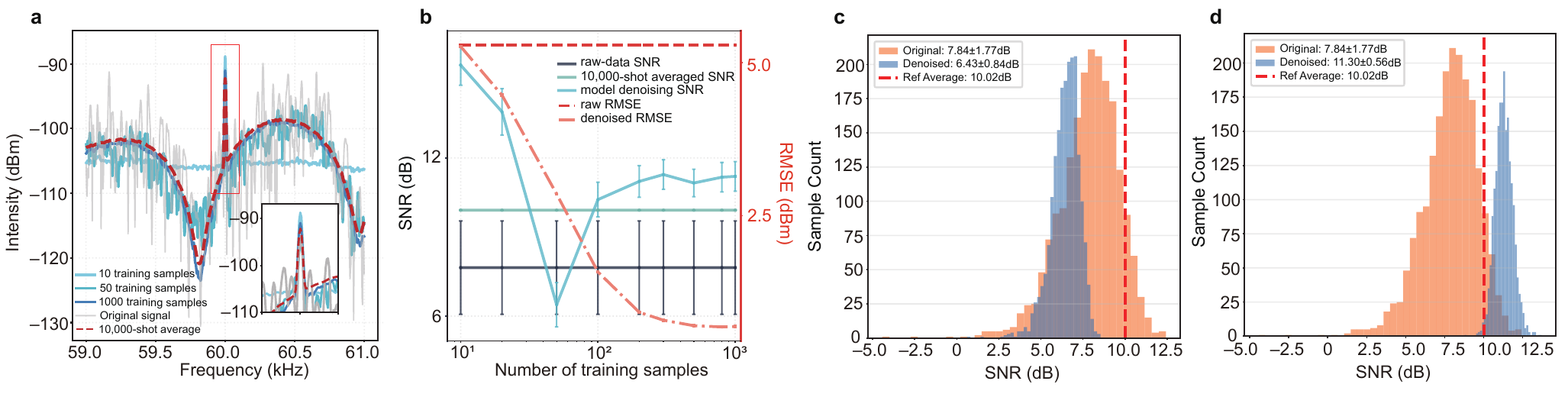}
    \caption{Transfer learning denoising for signals contaminated by multipath interference across different training sample sizes. (a) Spectra of noisy multipath signals: grey, raw noisy spectrum; light, medium and dark blue curves denote transfer learning outputs with 10, 50 and 1000 training samples, respectively; red dashed line represents the 10,000-shot averaging reference. The inset magnifies the main target peak region. 
(b) Denoising SNR and RMSE versus training sample size on a logarithmic axis. Black, blue and light blue curves denote raw-data SNR, 10,000-shot averaged SNR and model denoising SNR, respectively  (primary vertical axis, SNR (dB)); red and orange dashed curves represent raw RMSE and denoised RMSE, respectively (secondary vertical axis, RMSE (dBm)). (c,d) SNR distribution histograms on the held-out test set before and after denoising using 50 and 1000 training samples, respectively. 
    Orange distributions correspond to raw multipath-contaminated noisy spectra, blue distributions correspond to model denoised outputs, red dashed lines denote the SNR of the 10,000-shot averaged reference spectrum. Fine-tuning with 1000 samples elevates the mean SNR from $7.84\pm1.77$ dB to $11.30\pm0.56$ dB and narrows statistical dispersion, confirming stable multipath suppression.}
    \label{fig:Multi-path}
\end{figure*}

Multipath propagation widely exists in practical microwave environments. To verify the generalization capability of the model for multipath‑propagation scenarios and multiplicative noise, artificial multipath multiplicative noise is imposed on the open‑field monotone data.  A major merit of this artificial noise lies in the full controllability of interference parameters. This noise is applied exclusively within the 59–61 kHz frequency band surrounding the 60 kHz target tone. A three‑path channel consisting of  a direct line‑of‑sight path  and two delayed reflected paths is adopted with amplitude gains $[1.0,0.8,0.5]$, phase offsets $[0^\circ,90^\circ,180^\circ]$, and time delays $[0,0.8\ \mathrm{ms},1.0\ \mathrm{ms}]$. The atomic receiver acquires the composite spectrum, where periodic notches arise from constructive and destructive interference.  The input SNR of the transfer‑learning model is set to 7.84 dB via tuning the noise amplitude.

Figure \ref{fig:Multi-path} evaluates denoising performance for signals contaminated by multi-path effects. The spectra in Fig. \ref{fig:Multi-path}(a) show that transfer learning suppresses background noise and multi-path periodic notches while preserving the main target peak. When less than 50 training samples (light blue curve), the noise floor with periodic notches can not be reconstructed by the denoising model and yields high RMSE. Performance improves monotonically with training samples, and the spectrum from 1000 samples (dark blue curve) approximates the 10,000-smaple averaging reference. Quantitative curves in Fig. \ref{fig:Multi-path}(b) confirm a critical threshold of 50 samples. Below this threshold, although the SNR is high, it is difficult for the model to reconstruct  the noise floor with periodic notches (high RMSE, orange shaded curve). Effective denoising is achieved only when both low RMSE and high SNR are satisfied. Above the threshold, sufficient training data simultaneously increases SNR and decreases RMSE, attenuates multipath interference and mitigates signal distortion. The SNR histograms for 50 and 1000 training set (respectively in Fig. \ref{fig:Multi-path}(c) and Fig. \ref{fig:Multi-path}(d)) are plotted on the same target-domain test set. Larger training sets deliver higher average SNR and smaller statistical variance. Training with 1000 samples raises the mean SNR from \(7.84\pm1.77\) dB to \(11.30\pm0.56\) dB, verifying excellent stability of multipath suppression.

\subsection{Broadband interference }

\begin{figure}
    \centering
    \includegraphics[width=\linewidth]{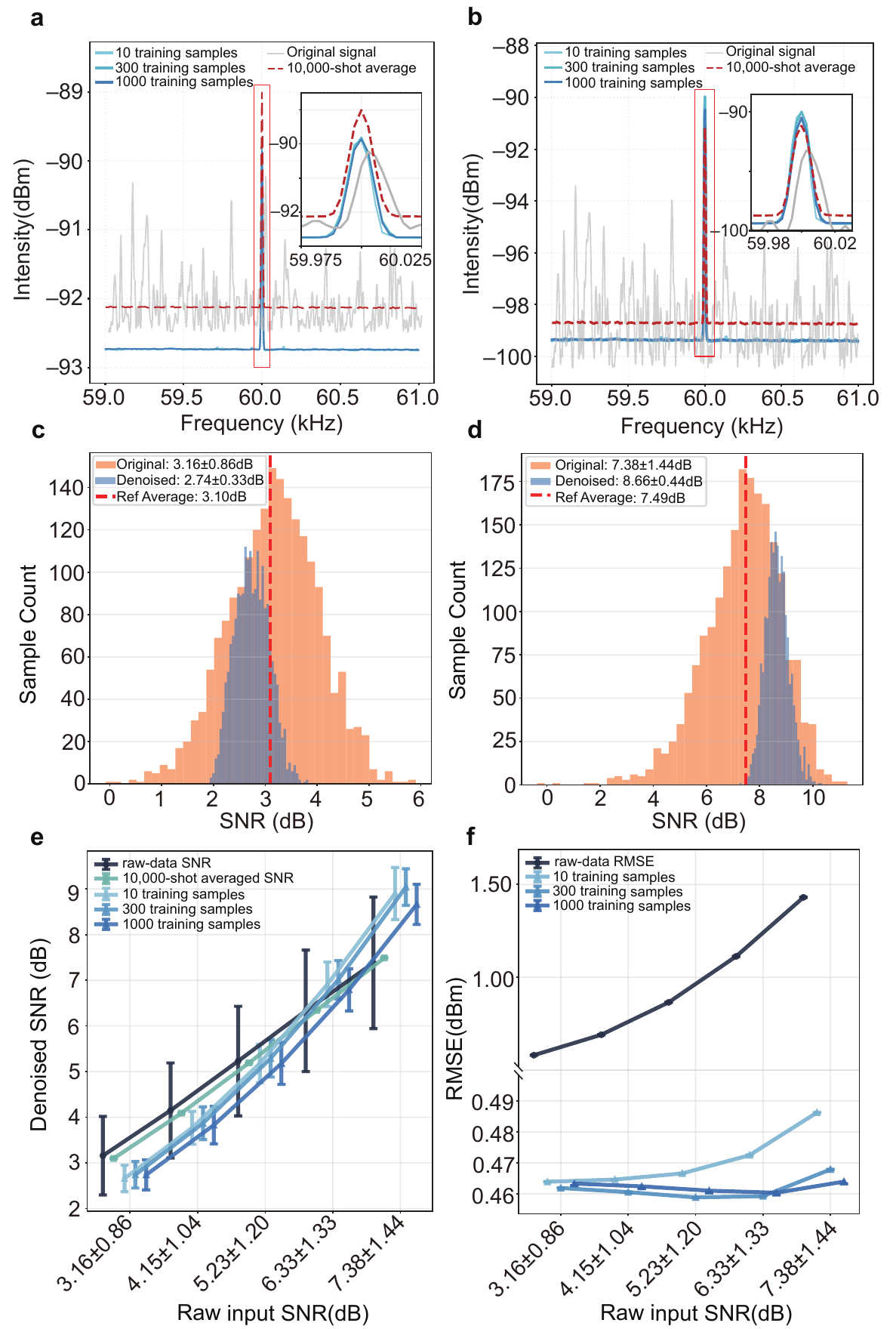}
    \caption{Transfer learning denoising under broadband suppression jamming across multiple input SNR levels and training sample sizes. (a,b) Denoised spectra for raw SNR of $3.16\pm0.86$ dB and $7.38\pm1.44$ dB: grey, raw interfered spectrum; light, medium and dark blue curves denote transfer learning outputs with 10, 300 and 1000 training samples, respectively; red dashed line represents the 10,000-shot averaging reference. Insets magnify the target peak region; the model suppresses wideband interference, with performance improving for larger training sets. (c,d) SNR distribution histograms before and after denoising at raw SNR of $3.16\pm0.86$ dB and $7.38\pm1.44$ dB using 1000 training samples. Orange, raw jammed spectra; blue, model denoised outputs; red dashed lines denote the SNR of the 10,000-shot averaged reference spectrum. SNR is calculated at the target 60 kHz peak (see Methods). (e) Denoised SNR (vertical axis) versus raw input SNR (horizontal axis) for models trained on 10, 300 and 1000 samples, benchmarked against raw-data and 10,000-shot averaged SNR. (f) RMSE (vertical axis) versus raw input SNR (horizontal axis) across training sample sizes. Larger training sets yield lower RMSE under identical interference conditions.}
    \label{fig:Wide-band}
\end{figure}

Finally, to test the model's anti‑jamming capability without prior knowledge of the jamming structure, we introduce the artificially added broadband suppression barrage jamming applied to the open-field data. A key advantage of this artificial jamming is the full controllability of interference parameters. Non‑coherent flat‑spectrum jamming spanning 59 kHz to 61 kHz is superimposed onto the original spectral data. By tuning the jamming‑to‑signal ratio,  five jammed datasets are generated with raw SNR (SNR of input to the transfer learning model) varying from $7.38\pm1.44$ dB down to $3.16\pm0.86$ dB.

Figures \ref{fig:Wide-band}(a) and (b) show the reconstruction results of transfer learning model fine-tuned on target-domain training sets of differnt sizes under broadband suppression jamming for raw mean SNR levels 3.16 dB and 7.38 dB. The results confirm that the model (gradient blue curves) effectively filters continuous wideband interference. The denoising capability improves with both training sample size and input SNR. The histogram for input SNR = 3.16 dB in Fig. \ref{fig:Wide-band}(c) shows that training with 1000 samples reduces the standard deviation of the SNR distribution from 0.86 to 0.33. And in Fig. \ref{fig:Wide-band}(d), when the input signal-to-noise ratio is 7.38 dB, the histogram shows that 1000-sample training shifts the SNR distribution rightward (increases total SNR in the test set from 7.38 dB to 8.66 dB) and reduces standard deviation from 1.44 to 0.44. Nevertheless, the mean SNR degrades slightly from 3.16 dB to 2.86 dB without observable improvement in signal‑to‑noise ratio. This indicates that the denoising gain in mean SNR becomes marginal under low input‑SNR conditions, even though the model can still suppress statistical fluctuations of output spectra. In that case, signal features are heavily buried under broadband jamming, such that the model cannot extract usable signal components to yield SNR improvement. As plotted in Fig. \ref{fig:Wide-band}(e), the 1000-sample model consistently outperforms the 10,000-shot averaging benchmark at fixed input SNR, while small-sample models suffer performance degradation in low-SNR regions. Figure \ref{fig:Wide-band} (f) illustrates RMSE against 10,000-sample averaging under variable input SNR. Denoised RMSE follows a valley-shaped trend and reaches the minimum 0.46 near input SNR 6.33 dB; larger training sets achieve lower RMSE across all conditions.  These results prove that the proposed transfer learning method possesses strong generalization capability against broadband jamming.

\section{Discussion}\label{sec5}

This study presents a transfer‑learning‑enhanced self‑supervised denoising pipeline built on established Transformer encoders and parameter transfer‑learning workflows to process Rydberg‑atom microwave spectra.
Our experiments reveal several key empirical insights for the denoising of Rydberg‑atom signal. 
First, there exists a critical training‑sample threshold for different senarios, ranging from 50 samples for FMCW and multipath‑corrupted signals up to 100 samples for dual‑tone signals containing weak secondary peaks. Below this threshold, the model can produce artefact‑ridden outputs with spuriously inflated SNR values, where apparent noise suppression comes from waveform distortion rather than true separation of signal and interference. With adequate fine‑tuning samples, the network gradually learns physically consistent spectral features and yields stable and valid denoising results.

Second, the fine‑tuned model exhibits excellent anti‑distortion and anti‑false‑alarm capability under extreme noisy conditions. When fed with pure noise spectra without valid Rydberg atomic signals, the well‑trained network avoids generating spurious spectral peaks and does not fabricate fake signal signatures. Quantitative evaluation further verifies that the proposed method maintains a low false‑alarm rate at the practical radar detection threshold of 5 dB. This robust pure‑noise suppression capability effectively prevents false detection, which is essential for reliable weak signal perception in complex electromagnetic interference environments.

Third, hierarchical‑freezing transfer‑learning achieves denoising performance nearly equivalent to full end‑to‑end retraining, with an SNR discrepancy constrained within 0.2~dB under matched experimental settings. Under the same hardware implementation and fixed hyper‑parameters, transfer learning reduces wall‑clock training time by $\sim 30$\%, demonstrating its advantage for small‑sample adaptation. Compared with those classical model‑driven algorithms that frequently distort or attenuate faint spectral peaks, our data‑driven method  benefits from the learned prior spectral knowledge and preserves physically meaningful spectral signatures while suppressing multipath clutter and broadband jamming. 

Nevertheless, several important limitations must be noted. Outdoor operation in extreme environments introduces time‑varying laser drift, non‑stationary clutter and unknown interference patterns that are not fully represented within our present datasets. The reported ~30\% reduction in wall‑clock training time is hardware‑ and hyperparameter‑dependent and may not generalize across different computing platforms.
Even with adequate fine‑tuning data, the denoising capability of the proposed model is inevitably constrained under extremely low‑SNR regimes, where target spectral features are heavily buried beneath interference. In such harsh scenarios, noise and jamming components dominate the spectral distribution, substantially weakening the model’s effective feature extraction capability and leading to degraded SNR improvement. Furthermore,  model generalisation depends heavily on the diversity of interference types covered within fine‑tuning datasets. The model can only effectively suppress interference patterns that are well represented in the training distribution. Consequently, out‑of‑distribution interference components that are unseen during the adaptation stage cannot be fully eliminated, resulting in observable performance degradation and residual spectral fluctuations in highly complex electromagnetic environments. 

Looking ahead, future research can advance along two primary directions. First, online incremental transfer‑learning strategies can be developed to continuously update model weights in response to time‑varying outdoor interference, alleviating performance drift under dynamically changing electromagnetic environments. Second, model compression and low‑latency inference optimisation will be indispensable for embedding the denoising module onto edge hardware, paving the way for fully field‑tested Rydberg‑atom radar systems. More broadly, This work demonstrates that transfer‑learning‑enhanced signal processing can mitigate practical bottlenecks for quantum atomic sensors.

\section*{Data availability}

All source data used to generate main-text figures are available in Zenodo: \url{https://doi.org/10.5281/zenodo.22940147}.

\begin{acknowledgments}

We acknowledge funding from the National Key R\&D Program of China (Grant no. 2022YFA1404003), the National Natural Science Foundation of China (Grants T2495252, 12104279,12574318,123B2062), Innovation Program for Quantum Science and Technology (Grant No. 2021ZD0302100), the Fund for Shanxi `1331 Project' Key Subjects Construction, 111 project (Grant No. D18001), PCSIRT (No. IRT\_17R70) and Sanjin Talent Program of Shanxi Province SJYC2025280.

The authors declare no competing interests.
\end{acknowledgments}

\section*{Appendix}
\subsection*{1. Dataset preparation}

Transmission spectral outputs are reshaped into tensors of dimension $(N,691,1)$, where $N$ is the sample count, $691$ denotes the per‑spectrum sequence length, and the final dimension corresponds to the network input channel. Before feeding into the model, each spectrum undergoes per‑sample Z‑score normalisation on dBm‑scale amplitudes \cite{HAN2012data}; inverse normalisation is performed after inference to restore physical dBm units for metric evaluation.

Both source‑domain pre‑training and target‑domain fine‑tuning adopt the \textit{Noise2Noise} two‑noisy‑sample pairing paradigm \cite{Calvarons2021niose2noise,Mansour2023noise2noise}, which removes the requirement for ground‑truth clean reference spectra.
The source‑domain dataset for baseline self‑supervised pre‑training contains $12\,000$ unpaired Rydberg atomic spectra, including single‑peak EIT/AT profiles and single‑tone microwave responses corrupted by open‑field noise. Source‑sample SNR ranges from $9\,\mathrm{dB}$ to $13\,\mathrm{dB}$ with a median value of $10.99\,\mathrm{dB}$. Two independent noisy realisations originating from the same underlying physical spectrum are sampled from the source pool; one serves as the network input and the other acts as the reconstruction target.
Source‑domain data encodes general statistical priors for intrinsic Rydberg spectral signatures and common noise patterns. Target‑domain datasets contain unseen signal morphologies and novel interference components, introducing domain shift for subsequent transfer‑learning adaptation.

Both source-domain and target‑domain data are partitioned into an $80\%$ training‑validation pool and a held‑out $20\%$ independent test set. Within the training‑validation pool, $10\%$ are randomly selected as the validation set for early‑stopping and model check pointing; the remaining $70\%$ are used for fine‑tuning training.

\subsection*{2. SNR and RMSE performance metrics}
For each spectrum, signal‑associated frequency bins are excluded when calculating noise power. The average noise power $P_\mathrm{noise}$ is calculated as the mean linear power of the remaining noise‑only bins. The signal‑to‑noise ratio is defined as
\begin{equation}
    \mathrm{SNR}=10\log_{10}\left(\frac{P_{\mathrm{sig,total}}}{P_\mathrm{noise}}\right),
\end{equation}
where $P_{\mathrm{sig,total}}$ is the total linear signal power \cite{Zhou2013}. All SNR statistics and histograms are computed exclusively on the held‑out $20\%$ test‑set samples.

Reconstruction quality is quantified by root‑mean‑square error (RMSE) in the logarithmic dBm power domain \cite{xie2025Comparison}. Multi‑shot time‑averaged spectra within each test file serve as approximate ground‑truth references $\bar P_{\mathrm{ref}}[k]$. For the $i$-th spectrum frame $P_i[k]$ at frequency bin $k$, with $N_{\mathrm{sample}}$ test frames and $K$ frequency bins:

\begin{equation}
    \mathrm{RMSE} = \sqrt{\,\frac{1}{N_{\mathrm{sample}}K}\sum_{i=1}^{N_{\mathrm{sample}}}\sum_{k=1}^{K}\big(P_i[k]-\bar P_{\mathrm{ref}}[k]\big)^2\,}.
\end{equation}
RMSE is in the unit of $\mathrm{dBm}$. Smaller values indicate a better agreement between the denoised outputs and the averaged reference.

\subsection*{3. Source-domain pre-training}

We implement an encoder‑only Transformer denoising architecture accepting $(N,691,1)$ noisy spectral tensors and producing denoised spectra of identical dimension. Input spectra are projected into 64‑dimensional latent features via a fully‑connected layer, followed by sinusoidal positional encoding to preserve frequency‑axis ordering information. Three stacked Transformer encoder blocks are used for feature extraction. Each block incorporates 8‑head self‑attention, a 128‑dimensional GELU‑activated feed‑forward network, residual connections, layer normalisation and Dropout ($0.1$). A final fully‑connected layer reconstructs output spectral amplitudes.

Pre‑training is optimised with mean‑squared‑error (MSE) loss. The Adam optimiser is used with an initial learning rate of $0.001$, linearly decaying to $1\times 10^{-5}$ over $20$ training epochs at batch size $16$. Ten percent of the pre‑training data is reserved as validation data. Model checkpoints are saved based on the lowest validation loss, and loss curves are logged for convergence monitoring. After pre‑training, batch inference is executed on held‑out test partitions, followed by inverse normalisation to recover dBm amplitude scale.

\begin{figure}[h!]
    \centering
    \includegraphics[width=1\linewidth]{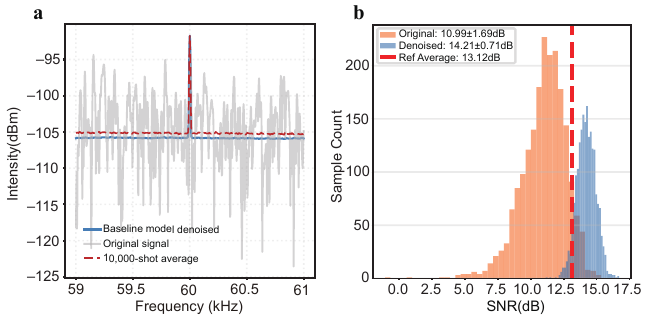}
    \caption{Denoising performance of the baseline pre-trained model.
    (a) Spectral comparison among raw noisy signal, baseline-model denoised output and 10\,000-shot averaged reference spectrum.
    (b) SNR-distribution histogram over test-set samples. Orange: raw noisy spectra, $\mathrm{SNR}=10.99\pm1.69\ \mathrm{dB}$; Blue: baseline-denoised outputs, $\mathrm{SNR}=14.21\pm0.71\ \mathrm{dB}$; red dashed line denotes the 10\,000-shot-averaged reference SNR of $13.12\ \mathrm{dB}$.
    The baseline model suppresses random noise and stabilises spectral baselines while preserving target spectral peaks on high-SNR homogeneous source-domain data. Direct deployment onto unseen target-domain interference conditions leads to notable performance degradation.}
    \label{fig:Baseline}
\end{figure}

Trained on source‑domain spectra with median SNR $10.99\,\mathrm{dB}$, the baseline model yields effective noise suppression for homogeneous high‑SNR input (Fig. \ref{fig:Baseline}). It flattens noisy spectral floors and retains target peak amplitude without obvious distortion. On test data, denoised mean SNR reaches $14.21\pm0.71\,\mathrm{dB}$, outperforming the $10\,000$‑shot‑averaged reference of $13.12\,\mathrm{dB}$, alongside reduced sample‑to‑sample statistical dispersion. Nevertheless, the baseline model degrades substantially when directly applied to unseen interference scenarios. Transfer‑learning fine‑tuning is therefore adopted: it leverages pre‑learned general spectral priors, adapts to domain shift with limited target‑domain measurements, and reduces overall computational overhead by avoiding full random‑initialisation retraining.

\subsection*{4. Target-domain fine-tuning}

As illustrated in Fig. \ref{fig:experimental}(c), our complete workflow consists of source‑domain pre‑training and subsequent target‑domain fine‑tuning. Under the hierarchical‑freezing strategy, the input fully‑connected layer, sinusoidal positional encoding and first two Transformer encoder blocks are frozen to retain generalised feature representations learned during pre‑training. Only the last Transformer encoder block and final reconstruction layer are updated for domain adaptation. This configuration results in $480\,000$ trainable parameters and supports efficient small‑sample adaptation across $10$–$1000$ target‑domain samples.

Fine‑tuning employs the Adam optimiser with initial learning rate $2\times 10^{-4}$, re‑using the identical learning‑rate‑decay schedule applied in pre‑training. Early‑stopping is enabled with a patience setting of $25$ epochs and batch size fixed to $16$. After fine‑tuning, inverse normalisation recovers physical dBm amplitude values. Normalised MSE is computed to quantify reconstruction error relative to multi‑shot averaged reference spectra. Wall‑clock training runtime and single‑sample inference latency are recorded to characterise computational efficiency.

\subsection*{5. Noise spectrum of the Rydberg system}

\begin{figure}
    \centering
    \includegraphics[width=\linewidth]{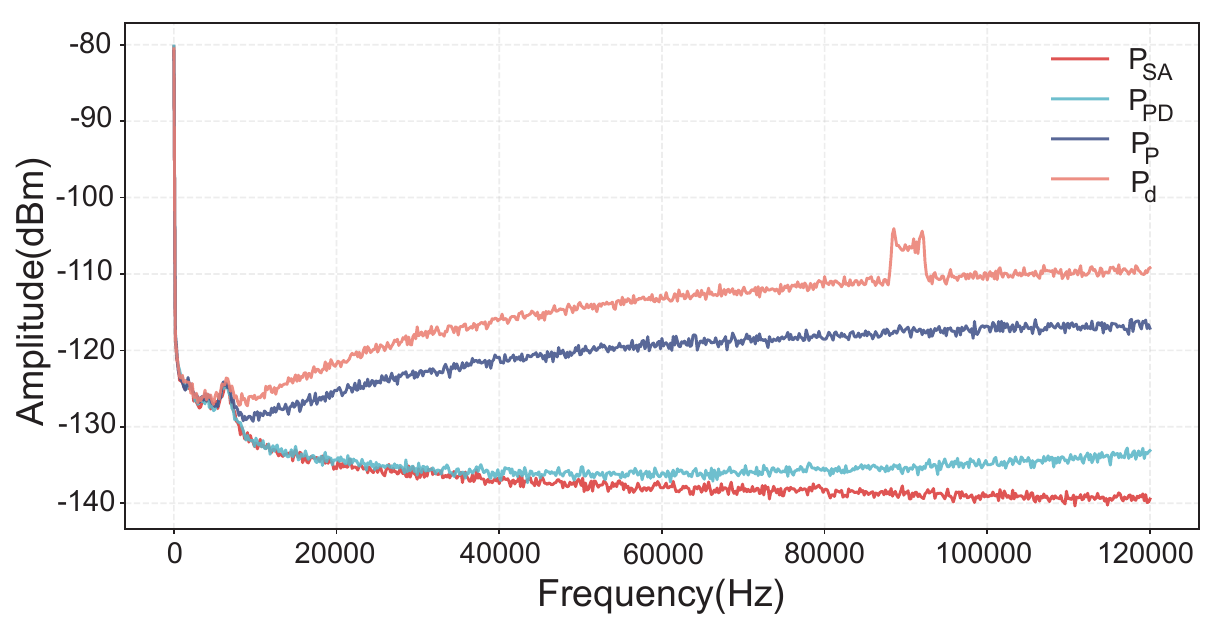}
    \caption{Noise spectrum. Measured with 100 Hz resolution bandwidth, temperature 25 $^\circ C$, probe laser power of 120 $\mu W$ . The $x$-axis denotes the frequency for spectral analysis, and the $y$-axis represents the noise power. The red line and cyan line correspond to the electronic noise of the spectrum analyzer ($P_{\rm SA}$) and detector noise ($P_{\rm PD}$), respectively. The dark-blue line indicates the readout noise of the probe laser alone ($P_{\rm p}$). Orange diamonds represents the readout noise when exciting atoms to the 48D ($P_{\rm d}$) Rydberg state. Experimental conditions match the measurement configuration in the main text.}
    \label{fig:noise}
\end{figure}

The noise distribution in this study was acquired using a single - channel photodetector, as shown in Fig.\ref{fig:noise}. Within the measurement range, the electronic noise contributions from the detector (blue curve, $P_{\rm PD}$) and the spectrum analyzer (red curve, $P_{\rm SA}$) are lower than the optical readout noise. The optical readout noise variation from 200 Hz to 2 kHz shows an inverse relationship with the analysis frequency \textit{f}, behaving as \( 1/f^{n} \)noise \cite{Su1990Explanation,CONFORTI2020noises}. This noise in this region mainly originates from probe laser noise  \cite{Nelson20241/f}. In the region from 2 to 40 kHz, the probe laser readout noise (deep blue curve, $P_{\rm p}$) and the readout noise with atoms excited to the 48D state ($P_{\rm d}$) gradually diverge. Their noise intensities are consistent with the relative levels of the respective spectra, maintaining the \( 1/f^{n} \)noise characteristic, indicating that the coupling laser noise dominates in this region. After 20 kHz, the noise is again dominated by the probe laser noise. Compared with the probe‑laser‑only case, the elevated noise level of \(P_{\rm d}\) demonstrates that atomic excitation to the 48D Rydberg state introduces additional noise components into the photodetector readout chain. The noise between 80 kHz to 100 kHz is induced by electromagnetic interference of unknown origin.

\subsection*{6. Lindblad master-equation of superheterodyne detection}

This Lindblad master‑equation model provides qualitative physical insight rather than quantitative spectral fitting against measured data. 

The Lindblad master equation is given as follows: $\text{d}\rho/\text{d}t=-i\left[H,\rho\right]/\hbar+L/\hbar$, where $\rho$ is the atomic density matrix, $H$ denotes the atom-light interaction Hamiltonian, and $\mathcal{L}[\rho]$ accounts for thermal decoherence, spontaneous emission and Doppler broadening. Assisted by a fixed-frequency local oscillator (LO), the atomic superheterodyne architecture realizes coherent frequency down-conversion to suppress thermal noise and improve detection performance.

Under the rotating wave approximation (RWA) that removes high-frequency non-resonant terms, the ensemble-averaged Hamiltonian $H=\sum_{k}H[\rho^{(k)}]$ of the four-level thermal atomic system yields the following matrix form , where $\Omega_{\text{s}}(t)$ is scenario-dependent signal Rabi frequency. This Hamiltonian has the following matrix form \cite{jing2020atomic}:    \begin{equation}
    H = \hbar \begin{pmatrix}
0 & -\frac{\Omega_{\text{p}}}{2} & 0 & 0  \\
-\frac{\Omega_{\text{p}}}{2} & \Delta_{\text{p}} & -\frac{\Omega_{\text{c}}}{2} & 0  \\
0 & -\frac{\Omega_{\text{c}}}{2} & \Delta_{\text{c}} + \Delta_{\text{p}} & -\frac{\Omega_{\text{s}}(t)}{2}  \\
0 & 0 & -\frac{\Omega_{\text{s}}(t)}{2} & \Delta_{\text{c}} + \Delta_{\text{p}} + \Delta_{\text{s}}\\
\end{pmatrix}.
\end{equation}
Here, $\Omega_{\text{p}},\Omega_{\text{c}}$, $\Omega_{\text{s}}$ and $\Delta_{\text{p}},\Delta_{\text{c}},\Delta_{\text{s}}$ are Rabi frequencies and detunings of probe, coupling and microwave fields. Two detection scenarios are studied under RWA: (1) dual-frequency fixed signal: $\Omega_{\text{s}}(t)=\Omega_{\text{s1}}\cos(\omega_{\text{s1}}t+\varphi_1)+\Omega_{\text{s2}}\cos(\omega_{\text{s2}}t+\varphi_2)$, producing steady-state beat signals for spectral calibration; (2) linear FMCW signal: $\omega_{\text{s}}(t)=\omega_0+2\pi kt$, $\Omega_{\text{s}}(t)=\Omega_{\text{s}}\cos[\omega_{\text{s}}(t)t+\varphi]$, generating time-modulated beats for dynamic high-precision sensing. Both superheterodyne beat signals are coherently encoded in atomic evolution for subsequent optical extraction and inversion.

The Lindblad superoperator $L=\sum_{k}L[\rho^{(k)}]$ is composed of single-atom superoperators, where $L[\rho^{(k)}]$ represents the Lindbladian and has the following form: 
\begin{equation}
    \frac{L[\rho^{(k)}]}{\hbar}=-\frac{1}{2}\sum_{m}\left(C_{m}^{\dagger}C_{m}\rho+\rho C_{m}^{\dagger}C_{m}\right)+\sum_{m}C_{m}\rho C_{m}^{\dagger},
\end{equation}
where $C_{1}=\sqrt{\Gamma_{e}}\left|g\right\rangle \left\langle e\right|$, $C_{2}=\sqrt{\Gamma_{r}}\left|e\right\rangle \left\langle r\right|$, and $C_{3}=\sqrt{\Gamma_{s}}\left|r\right\rangle \left\langle s\right|$, are collapse operators that stand for the decays from state $\left|e\right\rangle $ to state $\left|g\right\rangle $, from state $\left|r\right\rangle $ to state $\left|e\right\rangle $, from state $\left|s\right\rangle $ to state $\left|r\right\rangle $, with rates $\Gamma_{\text{e}}$, $\Gamma_{\text{r}}$, $\Gamma_{s}$, respectively. The Doppler effect is involved by the velocity integral with modification $\Delta'= \Delta + \vec{k} \cdot \vec{v}$, where $\vec{v}$ is the velocity, $\vec{k}$ is the wave vector of the laser. Because we are only concerned with the steady state here, i.e. $t\rightarrow\infty$, the Lindblad master equation can be solved using $\text{d}\rho/\text{d}t=0$. The complex susceptibility of the electromagnetically induced transparency (EIT) medium has the form $\chi(v)=(\lvert\mu_{ge}\rvert^{2}/\epsilon_{0}\hbar)\rho_{eg}$, where $\rho_{eg}$ is the element of density matrix solved using the master equation. The spectrum of the EIT medium can be obtained from the susceptibility using $T\sim e^{-{\rm Im}[\chi]}.$

\subsection*{7. Theoretical Analysis of Noise Reduction}

To clarify the noise reduction mechanism of the proposed transfer learning framework under practical interference, we analyze the objective function optimization for \textbf{additive noise} and \textbf{multiplicative noise}, combined with noise statistical properties and the law of large numbers (LLN). The mean squared error (MSE) loss $\mathcal{L}(a,b)=(a-b)^2$ is adopted for derivation, which can be generalized to other loss functions \cite{wiley2014mean}.

Let $x$ denote the clean Rydberg microwave sensing signal. For all noise components, we impose two general statistical constraints:
\begin{enumerate}
    \item Zero mean: The expectation of pure noise is $\mathrm{E}[\cdot] = 0$, i.e., no systematic measurement bias.
    \item Statistical independence: Noise is uncorrelated with the clean signal, satisfying $\mathrm{E}\left[x \cdot \text{noise}\right] = 0$.
\end{enumerate}

For a sensing signal corrupted by additive noise, the observed noisy input and target are formulated as
\begin{equation}
x_{\text{train},i} = x_i + n_{a1,i}, \quad
y_{\text{train},i} = x_i + n_{a2,i}
\end{equation}
where $n_{a1},n_{a2}$ are additive noise components, following the above assumptions. The empirical loss to be minimized is
\begin{equation}
    \min_\theta J(\theta) = \min_\theta \frac{1}{N}\sum_{i=1}^N \mathcal{L}\left(f_\theta(x_{\text{train},i}), y_{\text{train},i}\right).
\end{equation}

Substitute the additive signal model into the loss function:
\begin{equation}
    J(\theta) = \frac{1}{N}\sum_{i=1}^N \left[ f_\theta(x_i + n_{a1,i}) - \big(x_i + n_{a2,i}\big) \right]^2.
\end{equation}

When the sample size $N$ is sufficiently large, the empirical risk converges to the expected risk by LLN:
\begin{equation}
    J(\theta) \xrightarrow{N \to \infty} \mathrm{E}\left[ \left( f_\theta(x + n_{a1}) - x - n_{a2} \right)^2 \right].
\end{equation}

Expand the quadratic term:
\begin{equation}    \mathrm{E}\Big[\big(f_\theta(x+n_{a1})-x\big)^2\Big]
- 2\mathrm{E}\Big[\big(f_\theta(x+n_{a1})-x\big) n_{a2}\Big]
+ \mathrm{E}\big[n_{a2}^2\big].
\end{equation}
Using $\mathrm{E}[n_{a2}]=0$ and signal-noise independence, the cross term vanishes. Let $\sigma_{a2}^2 = \mathrm{E}[n_{a2}^2]$ be the constant variance of additive noise. We obtain
\begin{equation}
    \mathrm{E}\left[ \left( f_\theta(x + n_{a1}) - x - n_{a2} \right)^2 \right]
    = \mathrm{E}\left[ \left( f_\theta(x + n_{a1}) - x \right)^2 \right] + \sigma_{a2}^2.
\end{equation}
Since $\sigma_{a2}^2$ is independent of model parameter $\theta$, minimizing $J(\theta)$ is equivalent to minimizing the fitting error of the clean signal. The model learns a noise-agnostic mapping $f_\theta(x+n_{a1})\to x$ and suppresses additive interference.

For amplitude fading and gain fluctuation described by multiplicative noise, the signal model is defined as
\begin{equation}
x_{\text{train},i} = x_i \cdot (1 + n_{m1,i}), \quad
y_{\text{train},i} = x_i \cdot (1 + n_{m2,i})
\end{equation}
where $n_{m1},n_{m2}$ represent zero-mean multiplicative noise and satisfy $\mathrm{E}[x\cdot n_{mk}]=0,\,k=1,2$.

Substitute into the empirical loss:
\begin{equation}
    J(\theta) = \frac{1}{N}\sum_{i=1}^N \Big[ f_\theta\big(x_i(1+n_{m1,i})\big) - x_i(1+n_{m2,i}) \Big]^2.
\end{equation}

By LLN, the empirical risk converges to expectation:
\begin{equation}
    J(\theta) \xrightarrow{N \to \infty}
    \mathrm{E}\left[ \Big( f_\theta\big(x(1+n_{m1})\big) - x(1+n_{m2}) \Big)^2 \right].
\end{equation}

Expand the expectation, letting $A = f_\theta\big(x(1+n_{m1})\big)-x$:

\begin{equation}
    \mathrm{E}\left[A^2\right]
    -2\mathrm{E}\left[A x n_{m2}\right]
    +\mathrm{E}\big[ x^2 n_{m2}^2 \big].
\end{equation}

Since the multiplicative noise \(n_{m2}\) is statistically independent of both the clean signal $x$ and the noise \(n_{m1}\), the random variable \(Ax\) is also independent of \(n_{m2}\). Therefore, the expectation of their product factorizes as \(E[Ax \cdot n_{m2}] = E[Ax] \cdot E[n_{m2}]\). Given the zero-mean property of noise (\(E[n_{m2}] = 0\)), the cross term vanishes. Denote the residual term as a constant $C = E\big[x^2 n_{m2}^2\big]$, which is irrelevant to $\theta$. Then

\begin{equation}
\mathrm{E}\left[ \Big( f_\theta\big(x(1+n_{m1})\big) - x(1+n_{m2}) \Big)^2 \right]
= \mathrm{E}\left[A^2 \right] + C.
\end{equation}

Similarly, minimizing $J(\theta)$ is equivalent to optimizing the reconstruction loss of the clean signal $x$. The model automatically eliminates the distortion caused by multiplicative noise.

In the proposed framework, the model is first pre-trained on source-domain data containing mixed noises (source domain). The pre-trained parameters capture universal signal features and common noise characteristics. When migrating to real target scenarios with new noise distributions, we only perform fine-tuning with limited target data, rather than full retraining.

Under both additive and multiplicative interference, the objective function structure remains consistent across domains. The pre-trained knowledge effectively constrains the optimization direction, accelerates convergence, and reduces the required training samples. Random noise fluctuations are averaged out by LLN during training, so the model focuses on learning the intrinsic pattern of clean Rydberg signals instead of fitting noise components. This mechanism holds for all scenarios with mixed additive and multiplicative noises, explaining the superior denoising performance, higher SNR and lower time cost of the proposed transfer learning scheme.

\subsection*{8. Z-score normalization and its potential impact on SNR calculation}
Each individual spectral sequence is normalized via per-sample Z-score before feeding into the network \cite{HAN2012data}:
\begin{equation}
\tilde{x}_i=\frac{x_i-\mu(x)}{\sigma(x)}
\end{equation}
where $\mu(x)$ and $\sigma(x)$ are the mean and standard deviation computed per single spectrum over all frequency bins. After model inference, inverse Z-score transformation is applied to restore amplitude scale back to original dBm units before SNR and RMSE evaluation.

Per-sample Z-score normalizes global offset and variance for each spectrum, facilitating stable neural-network optimization. However, per-sample normalization could in principle distort relative amplitude between signal peaks and noise floor if noise power drastically changes from sample to sample. In our workflow, all SNR and RMSE metrics are computed on inverse-normalized spectra with original physical amplitude scale, never on intermediate normalized latent representations. All statistical evaluations are performed after de-normalization, so signal-noise power ratios retain their physical meaning and are not corrupted by normalization operations.

\end{document}